\documentclass[conference,9pt]{IEEEtran}
\usepackage{cite,amsmath,amssymb,graphicx,booktabs,array,multirow,url,xcolor}
\usepackage{newtxtext,newtxmath}
\usepackage{algorithm,algpseudocode}
\usepackage{balance}
\usepackage[hidelinks]{hyperref}
\newcommand{\sys}{Armint}

\begin{document}
\bstctlcite{ieeeauthorformat}
\title{Armint: Efficient INT8 Transformer Training on LineShine's Many-Core Armv9 CPUs}
\author{\IEEEauthorblockN{Zheng Zhou\textsuperscript{1,2}, Xiyong Wu\textsuperscript{1,2}, Jinxiao Zhang\textsuperscript{3},
Yunpu Xu\textsuperscript{1,2}, Xiongchuan Tan\textsuperscript{1,2}, Xihan Huang\textsuperscript{1,2}, and Haohuan Fu\textsuperscript{1,2}}
\IEEEauthorblockA{\footnotesize\textsuperscript{1}Tsinghua Shenzhen International Graduate School \quad
\textsuperscript{2}National Supercomputing Center in Shenzhen \quad
\textsuperscript{3}Tsinghua University}}

\maketitle
\setlength{\textfloatsep}{7pt plus 1pt minus 1pt}
\setlength{\intextsep}{6pt plus 1pt minus 1pt}
\setlength{\floatsep}{6pt plus 1pt minus 1pt}

\begin{abstract}
The Armv9-based LX2 CPUs in the LineShine supercomputer accelerate INT8 matrix operations, but system support for coordinating quantized computation, hierarchical memory, and distributed updates remains limited. We present \sys{}, an INT8 Transformer training system for Armv9 CPUs. It fuses matrix multiplication on the Scalable Matrix Extension (SME) with blockwise dequantization. It dynamically manages tensor placement across HBM and DDR, overlapping prefetches with computation. It pipelines gradient synchronization, parameter updates, and INT8 weight distribution across parameter groups. Across three Transformer models, \sys{} achieves single-die speedups of 4.36--5.19$\times$ over FP32 and 1.90--2.45$\times$ over BF16. INT8 training maintains quality comparable to FP32.
\end{abstract}


\section{Introduction}
INT8 training is an important approach to Transformer training that can balance training efficiency and model accuracy. It benefits from higher hardware arithmetic throughput while reducing memory footprint and data-movement overhead~\cite{mixed,chen2021actnn,optim8}. As Transformers become widely used in language, vision, and diffusion models~\cite{attention,radford2019language,vit,dit}, translating low-precision benefits into end-to-end training acceleration becomes increasingly valuable. Armv9 CPUs with the Scalable Matrix Extension (SME) provide a new hardware foundation: SME directly supports INT8 outer-product computation, while the many-core LX2 processors in the LineShine supercomputer combine high-bandwidth memory (HBM) with large-capacity DDR~\cite{chen2026capes}. However, an efficient INT8 training system that coordinates computation, memory management, and parallel execution on Armv9 CPUs is still lacking.

Most quantization work has focused on inference. GPTQ, AWQ, and SmoothQuant reduce inference costs by quantizing weights or activations~\cite{frantar2023gptq,lin2024awq,smooth}. Extending quantization to training requires handling the backward pass while keeping gradient estimates accurate enough for stable convergence~\cite{xi2023training,zhu2020towards,banner2018scalable}. SwitchBack accelerates vision-language model training with INT8 linear layers~\cite{wortsman2023stable}, while Jetfire combines per-block quantization with an INT8 dataflow to accelerate matrix computation and reduce memory traffic in Transformer training~\cite{jetfire}. Both systems use kernels and execution strategies designed for GPUs. Their results establish the potential of INT8 training, but leave open how to realize similar benefits on a many-core CPU, where matrix computation, tensor movement, and synchronization draw on a different set of hardware resources.

Arm-side efforts have instead focused on kernel optimization~\cite{chen2027smeinference} and application-specific training: KirbyMM optimizes floating-point matrix multiplication~\cite{huang2026kirbymm}, HStencil optimizes stencil computation~\cite{huang2025hstencil}, and application-oriented work explores large-scale floating-point model training~\cite{lx2}. These efforts establish a foundation for efficient floating-point execution on Arm. For INT8 training on LX2, the question is how to translate the processor's native INT8 throughput into faster Transformer training while preserving model quality comparable to FP32. End-to-end speedups depend on how forward and backward operators produce and consume quantized tensors and when parallel workers finish updating weights for the next iteration.

Closing this gap requires addressing challenges in computation, memory management, and parallel execution on Armv9 CPUs. First, partial sums with different scales must be dequantized separately in quantized training, whereas SME continuously accumulates integer outer products in ZA registers. Extracting and converting results at scale boundaries can introduce intermediate memory traffic, undermining low-precision throughput. An efficient implementation must preserve scale boundaries without repeatedly materializing intermediate matrices. Second, although INT8 quantization reduces memory requirements, HBM still cannot hold all training tensors, and DDR offers lower bandwidth. Tensors stored at different precisions have distinct lifetimes and access patterns, further complicating management of the memory hierarchy. Finally, INT8 accelerates local matrix computation, but cross-die gradient synchronization and optimizer updates still operate on FP32 data. The resulting imbalance leaves less computation available to hide synchronization and update latency. Scaling therefore requires overlapping gradient synchronization, parameter updates, and INT8 weight distribution through pipelining~\cite{li2020pytorch,narayanan2021efficient}.

To address these challenges, we present \sys{}, to our knowledge the first efficient INT8 training system for Transformers on Armv9 CPUs. It co-designs quantized computation, dynamic tensor placement across the memory hierarchy, and pipelined parameter updates and INT8 weight distribution. Our main contributions are as follows:
\begin{enumerate}
\item We design a fused SME matrix multiplication and dequantization kernel for block-quantized training. By organizing outer-product accumulation around block-scale boundaries and fusing partial-sum dequantization with FP32 output accumulation, the kernel reduces intermediate memory traffic.
\item We introduce dynamic tensor placement across the memory hierarchy. Tensor lifetimes and access patterns in the training dataflow guide HBM reuse across training phases. Dedicated cores prefetch tensors asynchronously to overlap data transfers with computation.
\item We design a distributed training pipeline that overlaps gradient synchronization, parameter updates, and INT8 weight distribution across parameter groups. This reduces waiting time after backpropagation while preserving synchronous training semantics.
\end{enumerate}

Across six GEMM shapes drawn from training, the fused INT8 kernel delivers 4.55$\times$ to 6.28$\times$ the throughput of FP32 KBLAS SGEMM. On GPT-2 Large, ViT-H/14, and DiT-XL/2, \sys{} achieves single-die training speedups of 4.81$\times$, 5.19$\times$, and 4.36$\times$ over FP32. The corresponding speedups over BF16 are 2.45$\times$, 2.08$\times$, and 1.90$\times$. At 1,024 ranks, it retains 75–80\% weak-scaling efficiency. Training losses and held-out metrics remain close to FP32 across all three models. Together, the fused kernel, dynamic tensor placement, and pipelined updates translate higher INT8 matrix throughput into faster training across language, vision, and diffusion models.

\section{Background and Motivation}\label{sec:background}
\subsection{Per-Block Quantization}
Outliers are elements whose magnitudes are substantially larger than those of most other elements in the same tensor. Under max-based quantization, outliers enlarge the group scale, reducing resolution for smaller values and increasing quantization error. Quantization granularity controls which values share a scale: per-tensor uses one group for the entire tensor~\cite{jacob2018quantization}, per-token groups activation rows~\cite{llmint8}, per-channel groups individual channels~\cite{wu2020integer}, and per-block partitions both matrix axes. For a group $b$, symmetric INT8 quantization is
\begin{equation}
s_b=\frac{\max_{x\in b}|x|}{127},\qquad
q_x=\operatorname{clip}\!\left(\mathcal{R}(x/s_b),-127,127\right),
\label{eq:quant}
\end{equation}
where $\mathcal{R}$ denotes rounding and dequantization gives $\hat{x}=s_bq_x$. Smaller quantization groups limit the influence of outliers but require more scale factors and greater scale-processing overhead.

\begin{figure}[!t]
\centering\includegraphics[width=\columnwidth]{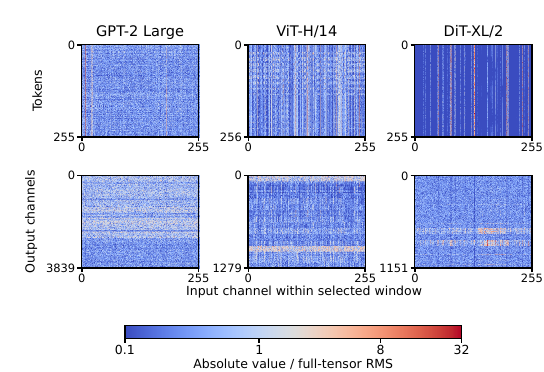}
\caption{Activations (top) and weights (bottom) in Transformer layers. Colors show absolute value divided by full-tensor RMS on a shared logarithmic scale. Panels retain all rows and 256 consecutive input channels.}\label{fig:distribution}
\end{figure}

We examine activations and weights in GPT-2 Large, ViT-H/14, and DiT-XL/2. Figure~\ref{fig:distribution} shows that activation magnitudes concentrate in particular input channels, while weights exhibit localized, block-like regions of elevated magnitude. These patterns favor scales that preserve local numerical ranges.

The quantization scheme must also support all three matrix products of a linear layer. With activations $X$, weights $W$, and output gradients $G$, these are
\begin{equation}
Y=XW^{\mathsf T},\qquad dX=GW,\qquad dW=G^{\mathsf T}X.
\label{eq:training}
\end{equation}
Per-token activation scales permit long integer reductions but do not isolate channel-wise outliers within a token. Per-channel scales match those outliers better, yet change along the reduction axis of $XW^{\mathsf T}$. Likewise, per-token gradient scales vary along the reduction axis of $G^{\mathsf T}X$.

For an outer-product engine, this distinction is critical: successive contributions to an output accumulator must share the same scale product until dequantization. SME retains integer partial sums in ZA and cannot apply floating-point scales inside integer accumulation. Arbitrary per-channel scales may even differ among the four reduction elements combined by one INT8 SMOPA. If the scale product remains constant for only one SMOPA step, the partial sum must be extracted and dequantized after each step, interrupting continuous accumulation.

Per-block quantization balances numerical locality and execution efficiency. Each two-dimensional block has its own scale, limiting outlier influence while allowing several outer-product instructions before extraction. Quantized matrix products require dequantization before floating-point consumers such as LayerNorm~\cite{ba2016layer} and GELU~\cite{hendrycks2016gaussian}. Jetfire dequantizes blockwise results before accumulating them on GPUs. On SME, partial sums must be extracted and dequantized before contributions with different scale products are mixed in the same ZA accumulator. Writing these partial sums to memory and reading them back introduces additional traffic.

\subsection{Armv9-based LX2 Processors}
\begin{figure}[!t]
\centering\includegraphics[width=\columnwidth]{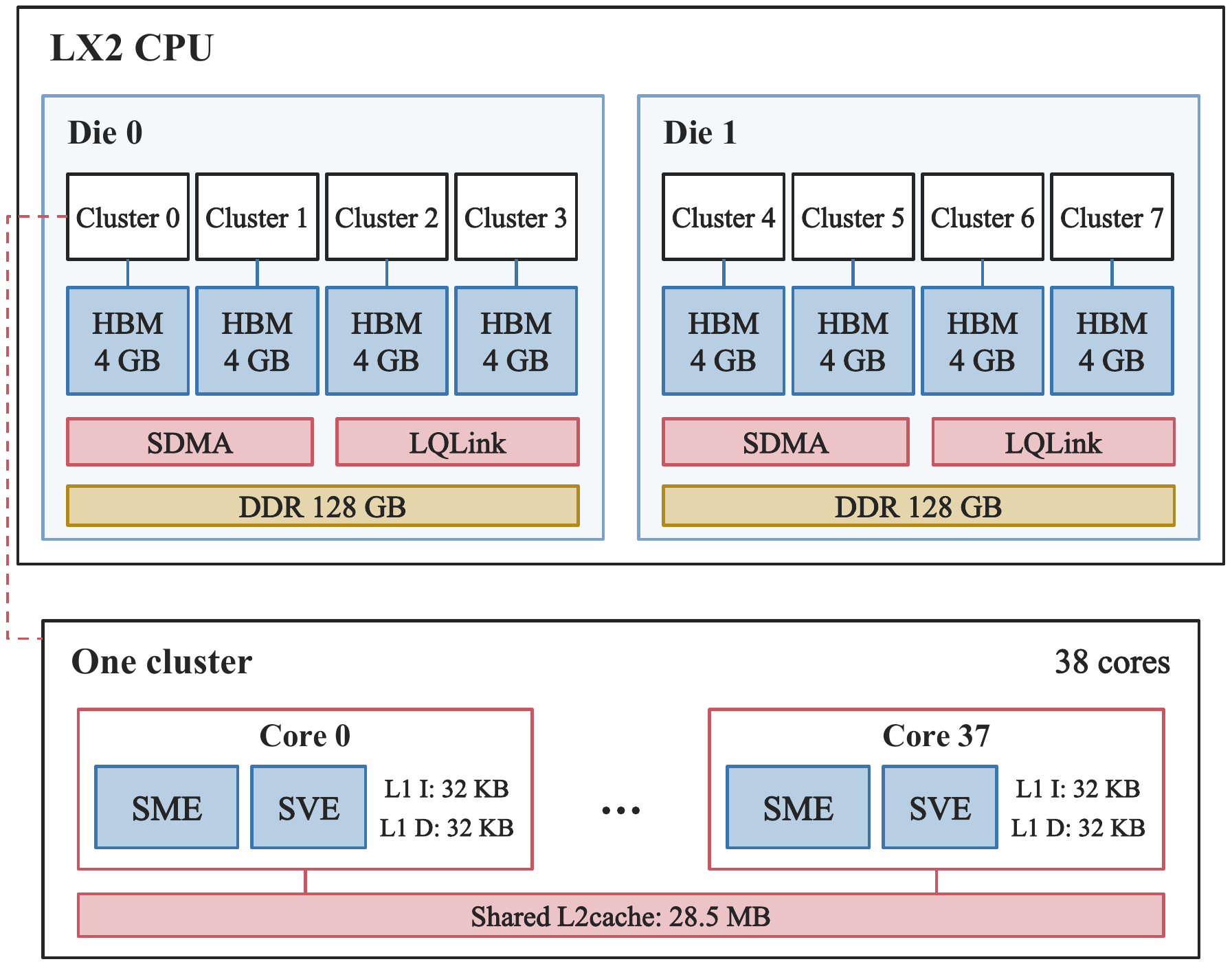}
\caption{LX2 hierarchy: two dies per processor and four clusters per die. Each cluster has 38 SME/SVE cores and local 4\,GB HBM; four clusters share access to 128\,GB die-local DDR. The dotted link expands one cluster.}\label{fig:cpu}
\end{figure}

Figure~\ref{fig:cpu} shows the Armv9-based LX2 processor in LineShine~\cite{lu2026lineshine}. Each processor has two dies, each containing four 38-core clusters. Each core has a 32\,KB L1 instruction cache and a 32\,KB L1 data cache; each cluster shares 28.5\,MB L2.

Each cluster accesses local 4\,GB HBM, while four clusters share their die's 128\,GB DDR. A processor provides 32\,GB HBM and 256\,GB DDR, with 4\,TB/s theoretical aggregate HBM bandwidth~\cite{xu2026xlsdft}. Access to another cluster's HBM or another die's DDR incurs non-uniform costs.

SME forms outer products from left-operand columns and right-operand rows and accumulates the results in the ZA matrix register~\cite{arm2024smeguide}. Each LX2 core provides 4\,KB of ZA storage, which can be organized as four $16\times16$ 32-bit accumulator tiles that retain and continuously accumulate matrix-product partial results, reducing intermediate memory traffic. INT8 SMOPA accumulates in INT32; dequantization requires extracting ZA slices into vector registers for conversion and scaling.

\textit{Implications for training.} SME increases the rate at which a core can consume INT8 operands, but the benefit depends on where those operands reside and when they become available. Quantizing a saved activation can make it small enough to remain in local HBM until backward. In contrast, quantizing the matrix operands leaves the cross-die gradient reduction in FP32. Faster local computation thus changes both the capacity needed for reuse and the time available to hide synchronization.

\section{System Design}\label{sec:design}
\subsection{Overview}\label{sec:overview}
We present \sys{}, an INT8 training system for Transformer-based models on Armv9 CPUs. \sys{} fuses SME matrix multiplication with dequantization for block-quantized operands. Within each rank, the runtime uses tensor lifetimes and access patterns to manage HBM residency dynamically and schedule asynchronous transfers between HBM and DDR. Within each die, ranks divide responsibility for parameter updates and pipeline gradient synchronization, updates, and INT8 weight distribution across groups.

\subsection{Fused Matrix Multiplication and Dequantization}\label{sec:kernel}
\begin{figure}[t]
\centering\includegraphics[width=\columnwidth]{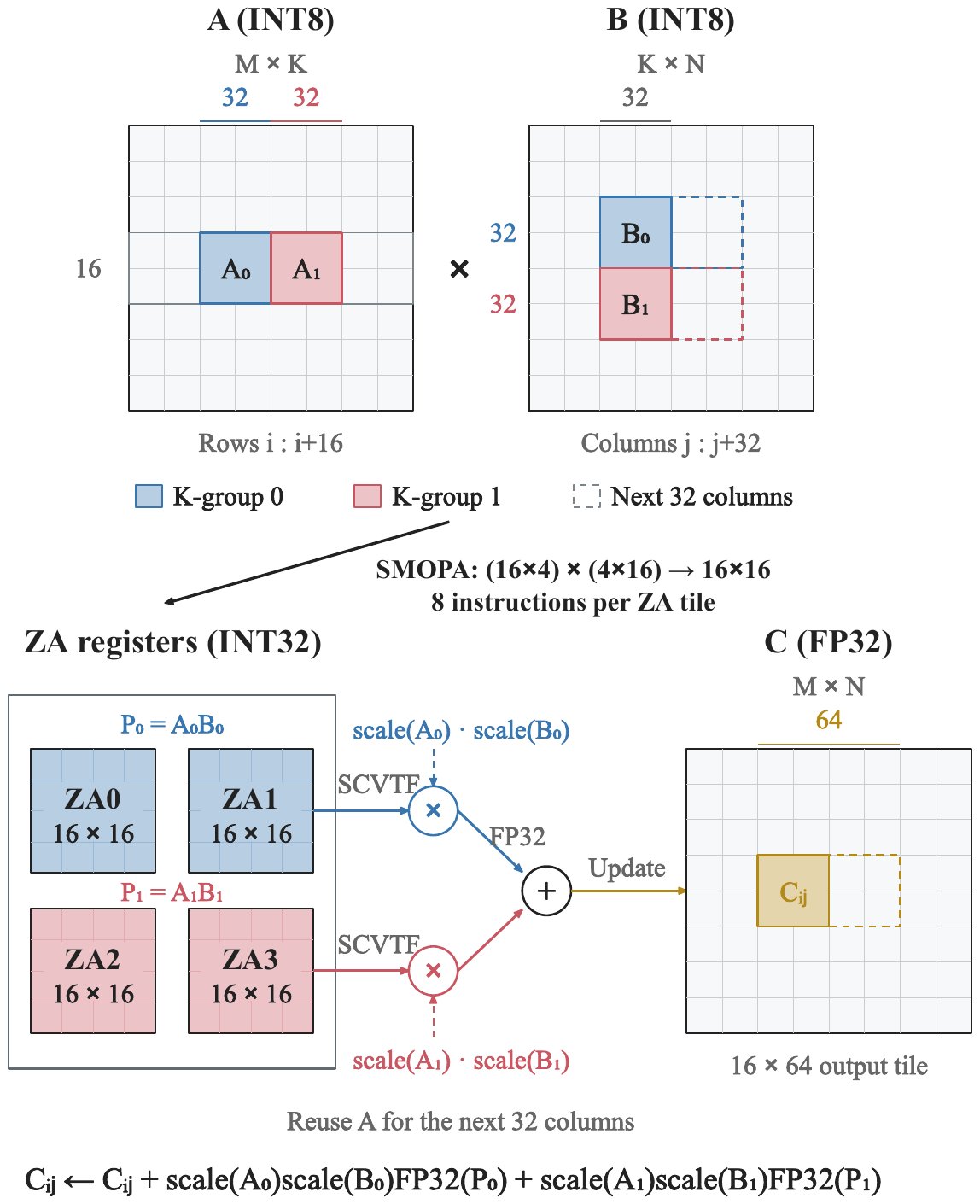}
\caption{Fused SME computation. ZA0/ZA1 and ZA2/ZA3 accumulate adjacent scale-aligned groups; extracted slices are dequantized and combined in FP32. Logical tiles map to ZA tiles and slices.}\label{fig:gemm}
\end{figure}

Quantized linear layers must dequantize their matrix products before passing them to FP32 operators. SME accumulates integer outer products in ZA, so partial sums with different scale products must be kept separate until dequantization. We fuse matrix multiplication and dequantization at these scale boundaries, combining contributions from adjacent reduction groups in a single FP32 output update. Figure~\ref{fig:gemm} traces the INT8 operands through ZA accumulation to the FP32 output.

Algorithm~\ref{alg:fused} uses FP32 scales and INT8 operands repacked for contiguous SME loads, with reusable packed buffers in local HBM. Within each reduction group, both operand scales remain constant along $K$. For example, $32\times32$ activation blocks and $64\times64$ weight blocks yield 32-element groups.

\begin{algorithm}[!htbp]
\caption{SME matrix multiplication with fused dequantization}\label{alg:fused}
\small
\begin{algorithmic}[1]
\Require Packed $Q_A,Q_B$, scales $S_A,S_B$, reduction groups $\mathcal K_g$
\Ensure FP32 output $C$; each output microtile spans two ZA tiles
\ForAll{output microtiles $(I,J)$ in parallel}
  \State $C_{I,J}\gets 0$
  \ForAll{successive group pairs $(g,g+1)$}
    \State Clear ZA0--ZA3
    \For{$h\in\{0,1\}$ with a valid group $g+h$}
      \State $\alpha_h\gets S_A(I,g+h)S_B(g+h,J)$
      \ForAll{four-element steps in $\mathcal K_{g+h}$}
        \State Load packed left and right operands
        \State SMOPA into ZA$[2h]$, then ZA$[2h+1]$
      \EndFor
    \EndFor
    \ForAll{output slices $s$}
      \State $v_0,v_1\gets$ extract corresponding ZA-pair slices
      \State $v\gets\alpha_0\operatorname{FP32}(v_0)$
      \State $v\gets\operatorname{FMA}(\alpha_1,\operatorname{FP32}(v_1),v)$ if valid
      \State $C_s\gets C_s+v$
    \EndFor
  \EndFor
\EndFor
\end{algorithmic}
\end{algorithm}

Each reduction group accumulates in a pair of ZA tiles: ZA0/ZA1 hold one group and ZA2/ZA3 the next, preserving their distinct scales. A single scale cannot recover the weighted sum once integer partial sums with different scales have been merged. Independent tiles expose accumulator parallelism, while consecutive MOPA instructions amortize conversion and output traffic. Extracted slices are converted, scaled, and accumulated directly into FP32 output. We organize the output into $16\times64$ tiles. For each pair of reduction groups, two $16\times32$ halves are updated in sequence, retaining the same $A$ operands in vector registers while switching to the corresponding $B$ columns and reusing ZA. This blocking reduces repeated operand loads within the available register capacity.

Table~\ref{tab:za-perf} compares combining one, two, or four reduction groups before updating $C$ (G1/G2/G4). All three configurations use four ZA tiles.

\begin{table}[!ht]
\centering
\caption{Single-core \texttt{perf} counters per prepacked HBM GEMM, $(M,N,K)=(1536,1280,5120)$. M denotes millions.}\label{tab:za-perf}
\small
\setlength{\tabcolsep}{4pt}
\begin{tabular}{@{}lrrrr@{}}\toprule
Grouping & Cycles (M) & Instr. (M) & IPC & Backend stall \\\midrule
G1 & 94.586 & 151.324 & 1.600 & 42.73\% \\
G2 & \textbf{78.592} & 130.684 & \textbf{1.663} & 42.91\% \\
G4 & 97.955 & \textbf{123.260} & 1.258 & 57.18\% \\\bottomrule
\end{tabular}
\end{table}

G4 uses two-row extraction and interleaved scheduling. G2 reduces instructions by 13.6\% versus G1 by amortizing output updates. Although G4 executes fewer instructions, its backend-stall fraction rises to 57.18\%, yielding more cycles. G2 shares an output update across two groups while each partial sum still receives its own scale before the two contributions are combined. G2 exposes four shorter FP32 accumulation chains, whereas G4 has two longer chains and reloads more activation vectors. Pairing reduction groups achieves the lowest cycle count among the evaluated configurations.

\sys{} retains FP32 for numerically sensitive normalization, nonlinear transformations, and residual accumulation, while executing the more arithmetic-intensive linear-layer matrix products in INT8. Fused matrix multiplication produces FP32 results for subsequent numerically sensitive operations. For block quantization, we use the Scalable Vector Extension (SVE)~\cite{stephens2017sve} for absolute-maximum reduction, scaling, rounding, and integer conversion. When a producer feeds an INT8 matrix product and supports fused quantization, it emits the INT8 operand and its scales directly, saving a separate quantization pass over its output. These operands and scales can also be retained for backward matrix products.

\subsection{Dynamic Tensor Placement across the Memory Hierarchy}\label{sec:memory}
\sys{} dynamically places tensors across HBM and DDR according to their lifetimes and access patterns. It keeps frequently reused tensors in HBM across training steps and reuses the remaining space as computation progresses. By prefetching new operands into buffers released by earlier operations, the runtime overlaps data transfers with computation across training phases.

\begin{figure}[!t]
\centering\includegraphics[width=\columnwidth]{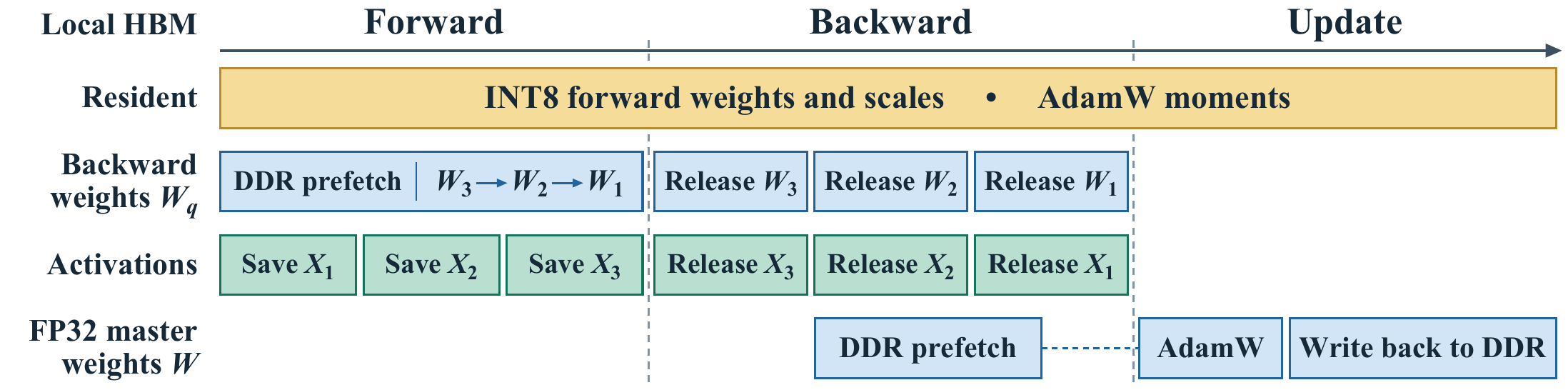}
\caption{Dynamic tensor placement during a training step. The forward pass saves activations ($X_1$, $X_2$, $X_3$) and prefetches weights in reverse order ($W_3$, $W_2$, $W_1$). The backward pass releases each local buffer after its last use.}\label{fig:lifecycle}
\end{figure}

A linear layer computes $XW^{\mathsf T}$ in the forward pass and $GW$ for the input gradient in the backward pass. To match these access patterns, each rank keeps the packed, transposed INT8 weights in local HBM for the forward pass and prefetches the untransposed INT8 weights $W_q$ from shared DDR ahead of each layer's backward computation. The FP32 scales for both layouts remain in local HBM, as do the first and second AdamW moments for the parameter shard that the rank updates.

Each NUMA domain reserves dedicated cores for management threads and maintains a transfer queue. While the other cores execute training operators, the management threads continuously service the queue, asynchronously prefetching tensors from DDR into HBM and writing updated data back to DDR. An operator can start as soon as its inputs are ready.

As shown in Fig.~\ref{fig:lifecycle}, the forward pass saves INT8 activations and their FP32 scales in local HBM in layer order. Meanwhile, the management threads begin prefetching $W_q$ into a circular HBM buffer in the order in which the backward pass uses the weights. During backpropagation, each layer reuses the saved activations and scales to compute $G^{\mathsf T}X$, avoiding a round trip through DDR. The input-gradient computation consumes the prefetched $W_q$ and releases its slot for the next prefetch. For numerically sensitive nonlinear operations, the runtime also prefetches the original FP32 inputs saved in DDR during the forward pass.

As backpropagation releases saved activations in reverse layer order, their HBM space becomes available for parameter updates. Late in backpropagation, each updater prefetches groups of FP32 master weights from its private DDR buffers into this space. The updater applies AdamW using the resident moments and quantizes the updated weights. Two HBM buffers alternate between computation and transfers. While the updater processes the current group, the management threads write the previous group back to DDR and refill its buffer with the next group.

\subsection{Pipelined Parameter Updates and INT8 Weight Distribution}\label{sec:parallel}
INT8 computation shortens backpropagation, leaving less time to hide gradient synchronization and making parameter updates and weight distribution more prominent. \sys{} uses the LX2 memory and communication hierarchy to distribute updates across ranks and pipeline these operations across parameter groups, reducing the wait after backpropagation.
\begin{figure}[t]\centering\includegraphics[width=\columnwidth]{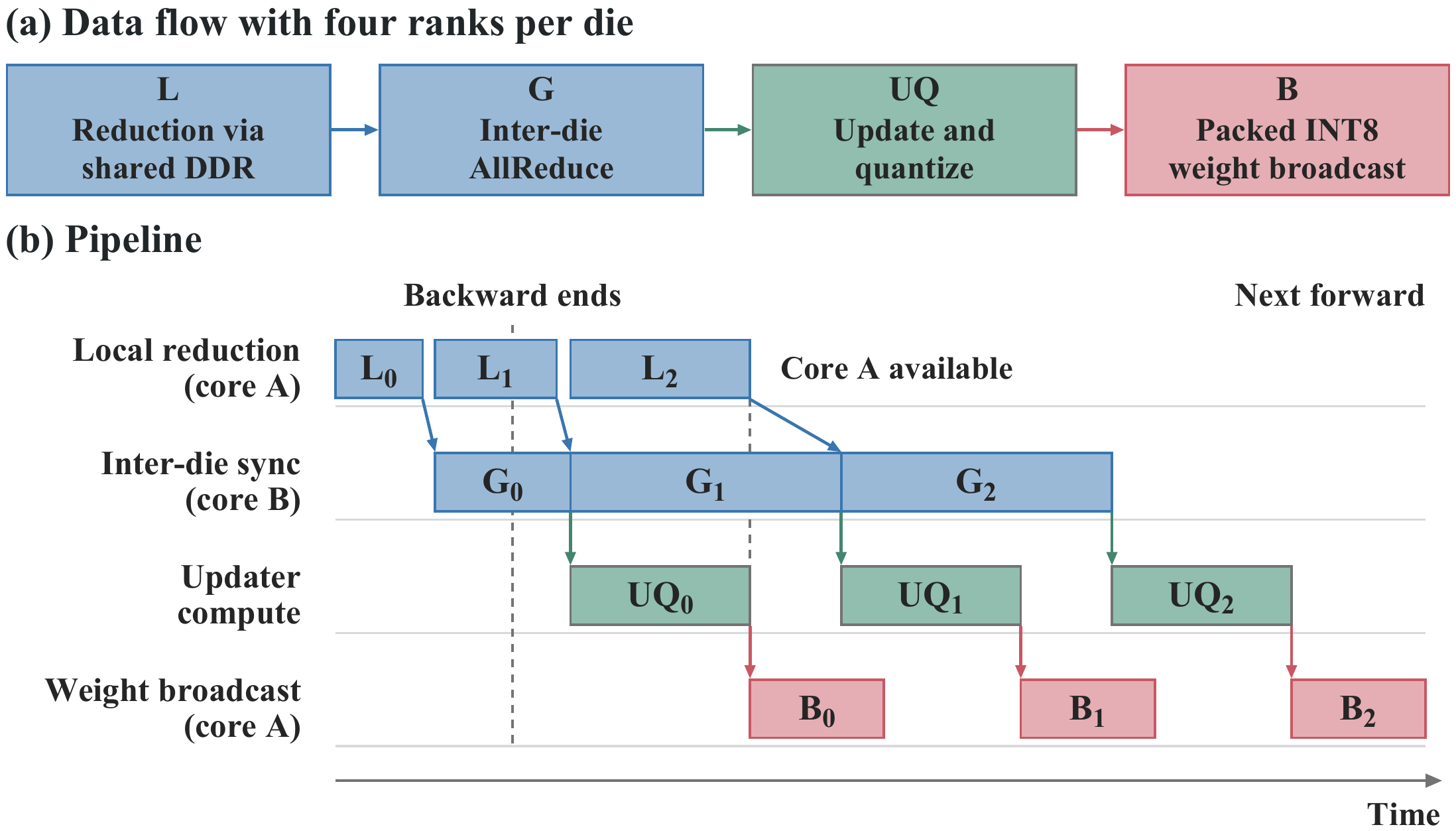}
\caption{Pipelined parameter updates and INT8 weight distribution. (a) Each group undergoes intra-die gradient reduction (L), inter-die synchronization (G), update and quantization (UQ), and weight broadcast (B). (b) Pipeline stages overlap across parameter groups.}\label{fig:pipeline}
\end{figure}

Each NUMA domain runs one rank that executes the full model on a local mini-batch. The four ranks on a die update disjoint parameter shards, sharing the optimizer workload and storage costs. As the updater for its shard, each rank forms groups of similar size in the order gradients become ready, keeping each tensor intact.

During backpropagation, each rank computes its local gradients (Fig.~\ref{fig:pipeline}(a)). For each group, the updater reads its own FP32 gradients directly and adds those written to shared DDR by the other three ranks, avoiding a redundant copy. Updaters for the same shard across dies then synchronize the reduced gradients using FP32 AllReduce.

Each rank dedicates one core to intra-die reduction and another to inter-die synchronization (Fig.~\ref{fig:pipeline}(b)). After local backpropagation, the compute cores update and quantize each group once its gradients are synchronized, then queue its weights for asynchronous distribution. Once intra-die reduction finishes, the reduction core services this queue. Decoupling updates from distribution lets the broadcast of an earlier group overlap with the update of the current group and synchronization of a later group.

The updater writes the untransposed INT8 weights and scales to shared DDR and broadcasts the packed, transposed INT8 weights directly into each rank's local HBM. The next forward pass starts only when all groups are ready, preserving synchronous training semantics.

\begin{table}[!ht]
\centering
\caption{Broadcast payload per die per step and distribution time for two weight formats in 16-rank INT8 training.}\label{tab:distribution}
\small
\begin{tabular*}{\columnwidth}{@{\extracolsep{\fill}}lrrrr@{}}\toprule
& \multicolumn{2}{c}{Payload (MB)} & \multicolumn{2}{c}{Distribution time (ms)} \\
\cmidrule(lr){2-3}\cmidrule(l){4-5}
Model & FP32 & INT8 & FP32 & INT8 \\\midrule
GPT-2 Large & 2,831 & 802 & 391.6 & 47.5 \\
ViT-H/14 & 2,517 & 713 & 351.3 & 38.7 \\
DiT-XL/2 & 1,790 & 547 & 222.5 & 42.0 \\\bottomrule
\end{tabular*}
\end{table}

Table~\ref{tab:distribution} compares two broadcast formats in 16-rank INT8 training. When the updater broadcasts FP32 weights, each receiver quantizes, transposes, and packs them locally. In \sys{}, the updater performs these operations once and broadcasts the packed INT8 weights. Receivers copy the scales from shared DDR. With all groups prepared in advance, we measure the time from the first broadcast until all receivers have their forward weights ready. Direct INT8 broadcast reduces payload by 69.5--71.7\% and eliminates redundant weight preparation at the receivers, shortening distribution time.

\section{Evaluation}\label{sec:evaluation}
\setlength{\textfloatsep}{7pt plus 1pt minus 1pt}
\setlength{\intextsep}{6pt plus 1pt minus 1pt}
\setlength{\floatsep}{6pt plus 1pt minus 1pt}
We evaluate GPT-2 Large, ViT-H/14, and DiT-XL/2 on the Armv9-based LX2 processors of the LineShine supercomputer. The FP32 baseline uses PyTorch backed by KBLAS, a vendor-provided BLAS library with SME support~\cite{hikunpenghpckit}. FP32, BF16, and INT8 performance tests use the same inputs, batch sizes, rank counts, and core allocations. Figure~\ref {fig:kernel-throughput} reports the median measured throughput for both INT8 and KBLAS. Speedups over BF16 use measurements from the same round. Figure~\ref{fig:scaling}(a) compares steady-state training performance.

\subsection{Fused-Kernel Throughput}
\begin{figure}[!htbp]
\centering\includegraphics[width=\columnwidth]{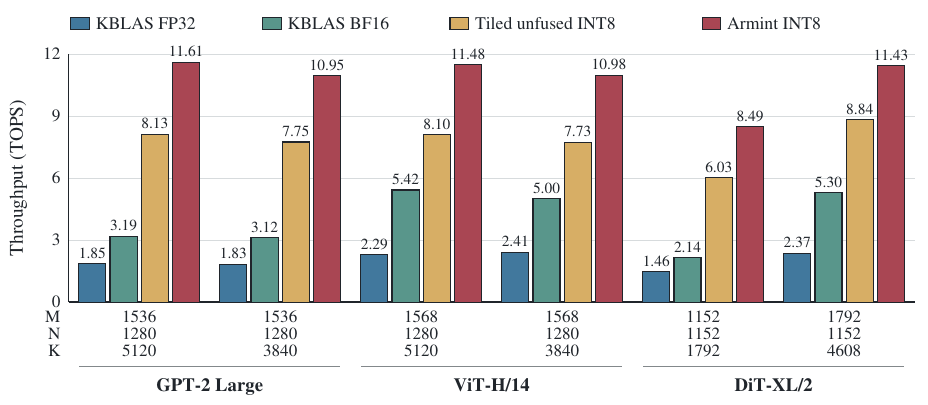}
\caption{Effective GEMM throughput for DDR inputs and HBM outputs. $(M,N,K)$ are the executed INT8 dimensions. All four implementations use the same input and output placement and node configuration. KBLAS BF16 uses BF16 inputs and outputs, with input conversion outside the timed region.}\label{fig:kernel-throughput}
\end{figure}

Figure~\ref{fig:kernel-throughput} compares six GEMM shapes, two per model, on one NUMA domain with 34 threads for GPT and 36 for ViT and DiT. All kernels read from die-local DDR and write to local HBM. For both INT8 kernels, timing starts with quantized operands and includes repacking, GEMM, dequantization, and the final FP32 write.

Throughput is $2MNK/(10^{12}t)$ TOPS for all precisions, counting two operations per multiply-add and measuring $t$ in seconds. The \sys{} fused kernel delivers 4.55--6.28$\times$ the throughput of FP32 KBLAS, 2.01--3.72$\times$ that of BF16 KBLAS, and 1.29--1.43$\times$ that of tiled unfused INT8. Tiled unfused INT8 uses identical scales but writes INT32 partial sums to a preallocated HBM buffer and reads them back for dequantization. All five input-gradient GEMMs use 64-element reduction groups. The $1152\times1152\times1792$ DiT weight-gradient GEMM uses 32-element groups because its operand blocks are $64\times64$ and $32\times32$. At fixed $K$, halving the group length doubles the partial sums buffered and reread. Applying the scales as partial sums leave ZA eliminates these transfers, yielding a 1.41$\times$ throughput gain on this shape.

\subsection{Training Performance and Scaling}
\begin{figure}[!htbp]
\centering\includegraphics[width=\columnwidth]{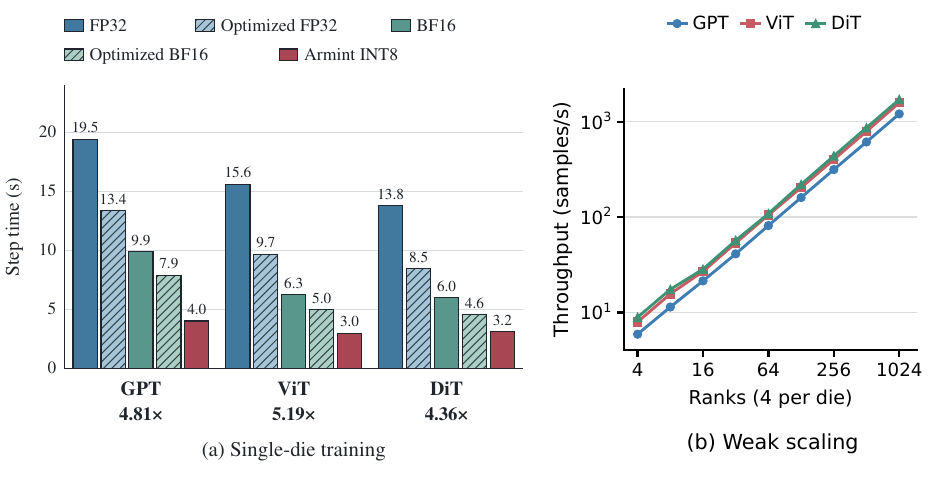}
\caption{(a) Single-die step times. Speedups below the model names compare Armint INT8 with the original FP32 baseline. (b) INT8 weak-scaling throughput at fixed local batch size for each model.}\label{fig:scaling}
\end{figure}

\textit{Single-die performance.} Figure~\ref{fig:scaling}(a) compares full training steps on one die with four ranks, including gradient reduction, parameter updates, and weight synchronization. Local batch sizes are 6 for GPT and ViT and 7 for DiT. For GPT, ViT, and DiT, \sys{} INT8 achieves full-step speedups of 4.81$\times$, 5.19$\times$, and 4.36$\times$ over ordinary FP32 and 2.45$\times$, 2.08$\times$, and 1.90$\times$ over ordinary BF16. Enabling dynamic tensor placement and pipelined updates yields 1.45--1.63$\times$ for Optimized FP32 over ordinary FP32 and 1.25--1.31$\times$ for Optimized BF16 over ordinary BF16.

\textit{Weak scaling.} Figure~\ref{fig:scaling}(b) projects throughput at $R$ ranks from the measured four-rank throughput $Q_4$ as $Q_R=Q_4(R/4)E_R$. We retain the original implementation's measured efficiencies $E_R$ at each scale, with four ranks per die and sixteen per node. At 1,024 ranks, GPT, ViT, and DiT reach 1,211, 1,583, and 1,714 samples/s, corresponding to scaling efficiencies of 80.09\%, 77.84\%, and 75.26\%.

\subsection{Systems Ablation}
Table~\ref{tab:ablation} starts from an INT8 baseline using fused matrix multiplication and dequantization. We first enable the training pipeline, then add dynamic tensor placement and asynchronous transfers to measure the incremental benefit of each stage.

\begin{table}[!htbp]
\centering
\caption{Incremental speedup ($\times$) as optimizations are added in order to the INT8 baseline. Each row is relative to the preceding configuration.}\label{tab:ablation}
\small
\setlength{\tabcolsep}{3pt}
\begin{tabular}{@{}llrrr@{}}\toprule
Model & Added optimization & 16 ranks & 64 ranks & 128 ranks \\\midrule
\multirow{2}{*}{GPT} & + Training pipeline & 1.10$\times$ & 1.68$\times$ & 2.40$\times$ \\
 & + Memory management & 1.61$\times$ & 1.71$\times$ & 1.68$\times$ \\\midrule
\multirow{2}{*}{ViT} & + Training pipeline & 1.37$\times$ & 2.25$\times$ & 3.28$\times$ \\
 & + Memory management & 1.57$\times$ & 1.52$\times$ & 1.70$\times$ \\\midrule
\multirow{2}{*}{DiT} & + Training pipeline & 1.39$\times$ & 2.31$\times$ & 2.95$\times$ \\
 & + Memory management & 1.57$\times$ & 1.62$\times$ & 1.80$\times$ \\\bottomrule
\end{tabular}
\end{table}

The pipeline accelerates training by 1.10--3.28$\times$. Its contribution grows with rank count for all three models as the time spent in synchronization increases. Memory management provides a further 1.52--1.80$\times$. For ViT, the full system reduces step time from 7.98 to 3.69\,s at 16 ranks. At 128 ranks, the pipeline alone lowers step time from 22.01 to 6.72\,s. Memory management brings it down to 3.95\,s. Adding memory management to the pipeline further improves the throughput of the three models, showing that better access to local data still matters when communication already overlaps computation.
\begin{figure*}[!t]
\centering\includegraphics[width=\textwidth]{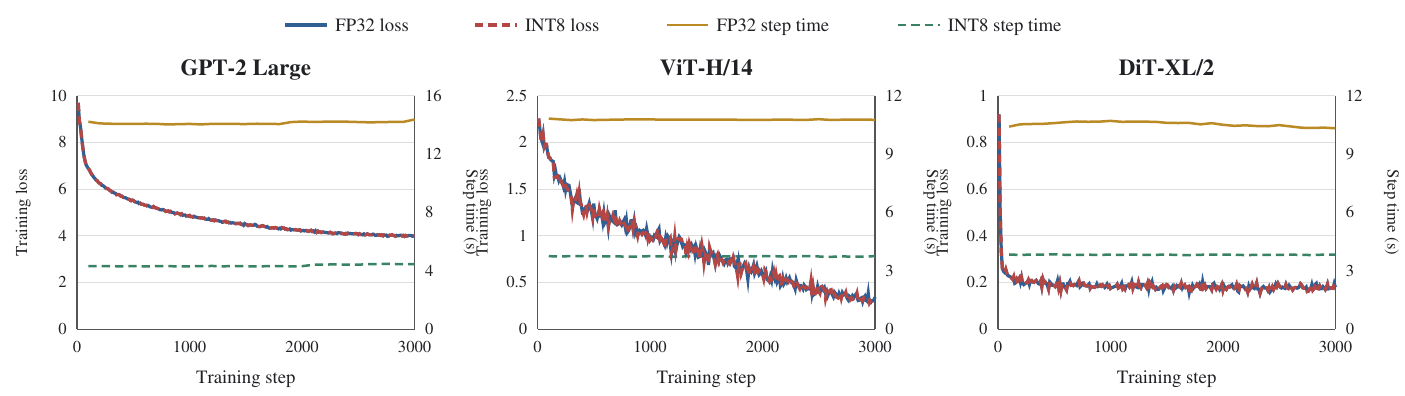}
\caption{Training loss (left axis, 10-step means) and step time (right axis, 100-step medians). Blue and red denote FP32 and INT8 loss. Yellow and green denote Optimized FP32 and INT8 step time.}\label{fig:loss}
\end{figure*}
\subsection{Activation Residency and Prefetching}
Table~\ref{tab:hbm-coverage} separates two ways that backward operators obtain saved activations from HBM. We count nonparameter tensor elements at each backward read. Resident elements remain in HBM from forward until use. Prefetched elements originate in DDR and reach HBM through the activation buffer. Their sum is the HBM read coverage. We measure timeliness separately as the fraction of scheduled activation transfers that finish before the first consumer requests the data.

% Table IV

\begin{table}[!htbp]
\centering
\caption{Saved-activation HBM read coverage at 16 ranks. Residency and prefetch coverage count elements. Timeliness counts transfers.}\label{tab:hbm-coverage}
\small
\setlength{\tabcolsep}{3pt}
\begin{tabular*}{\columnwidth}{@{\extracolsep{\fill}}lrrrr@{}}\toprule
Model & Resident & Prefetched & HBM coverage & On-time prefetch \\\midrule
GPT-2 Large & 57.14\% & 31.51\% & 88.65\% & 100\% \\
ViT-H/14 & 64.68\% & 35.30\% & 99.98\% & 100\% \\
DiT-XL/2 & 52.23\% & 47.68\% & 99.91\% & 100\% \\\bottomrule
\end{tabular*}
\end{table}

Across the three models, residency accounts for 52.23--64.68\% of reads. Prefetching adds 31.51--47.68 percentage points, bringing HBM coverage to 88.65--99.98\%. DiT benefits most from prefetching, which supplies almost as many elements as residency alone. For ViT, the resident fraction is largest, but prefetching still supplies over a third of the elements read during backward. All activation prefetches completed before first use, yielding a 100\% on-time prefetch rate for all three models. These results support complementary roles: INT8 improves residency, while HBM residency and asynchronous transfers help supply data to faster integer computation.

\subsection{Parameter Sharding and Weight Distribution}
Table~\ref{tab:sharding} compares three INT8 configurations with the same dynamic tensor placement, intra-die gradient reduction, and inter-die synchronization. In \textit{Replicated}, ranks exchange synchronized gradient shards. Each rank then updates the full model and quantizes its linear-layer weights. In \textit{Sharded + FP32}, the four ranks on each die update disjoint parameter shards and broadcast FP32 weights for local quantization and packing. In \sys{}, each updater directly broadcasts packed INT8 weights.

Sharding reduces redundant computation and lowers per-rank storage for AdamW moments by 75\% on average, allowing both moments to reside entirely in local HBM. Direct INT8 distribution reduces communication volume and eliminates repeated quantization and packing at the receivers. Compared with Replicated, \sys{} achieves full-step speedups of 1.212$\times$, 1.277$\times$, and 1.345$\times$ for GPT, ViT, and DiT, respectively, demonstrating the complementary benefits of parameter sharding, hierarchical memory management, and low-precision weight distribution.

\begin{table}[!htbp]
\centering
\caption{Full training step times (s) under different parameter update and weight distribution strategies on 16 ranks within a single node.}\label{tab:sharding}
\small
\renewcommand{\arraystretch}{1.15}
\setlength{\tabcolsep}{3pt}
\begin{tabular*}{\columnwidth}{@{\extracolsep{\fill}}lrrr@{}}\toprule
Model & Replicated & Sharded + FP32 & \sys{} \\\midrule
GPT-2 Large & 5.651 & 5.143 & \textbf{4.662} \\
ViT-H/14 & 4.713 & 4.124 & \textbf{3.690} \\
DiT-XL/2 & 5.057 & 3.966 & \textbf{3.760} \\\bottomrule
\end{tabular*}
\end{table}

\subsection{Training Quality}
Figure~\ref{fig:loss} shows training loss and step time over 3,000 steps on 16 ranks. Global batch sizes are 96 for GPT-2 Large and ViT-H/14 and 112 for DiT-XL/2. GPT-2 Large uses WikiText-103~\cite{merity2017pointer}, ViT-H/14 uses Imagenette, and DiT-XL/2 uses precomputed Imagenette latents. The FP32 and INT8 runs use the same initialization, input order, learning rate, and random seed. Their losses show similar downward trends.

At the same global batch size, \sys{} INT8 improves training throughput over Optimized FP32 by 3.12$\times$, 2.90$\times$, and 2.57$\times$ for GPT, ViT, and DiT, respectively.
\pagebreak

Table~\ref{tab:quality} evaluates the step-3,000 checkpoints from the runs in Figure~\ref{fig:loss}. For GPT-2 Large, validation and test PPL are 0.425\% and 0.566\% higher with INT8 than with FP32. On 3,925 validation images with standard preprocessing, INT8 ViT-H/14 gains 0.331 percentage points in Top-1 accuracy and loses 0.127 points in Top-5 accuracy relative to FP32. DiT-XL/2 EMA loss and MSE each differ by less than 0.043\% on 3,925 held-out latents with matched diffusion timesteps and noise. Across all three tasks, \sys{} shortens training steps while achieving held-out quality comparable to FP32.

\begin{table}[!htbp]
\centering\caption{Quality of FP32 and INT8 models after 3,000 training steps on WikiText-103 validation and test splits, Imagenette validation images, and their precomputed latents.}\label{tab:quality}
\small
\renewcommand{\arraystretch}{1.15}
\setlength{\tabcolsep}{3pt}
\begin{tabular}{@{}llrr@{}}\toprule
Model & Metric & FP32 & INT8 \\\midrule
GPT-2 Large & Validation PPL $\downarrow$ & 53.4399 & 53.6669 \\
    & Test PPL $\downarrow$ & 53.6590 & 53.9629 \\\midrule
ViT-H/14 & Top-1 (\%) $\uparrow$ & 71.618 & 71.949 \\
    & Top-5 (\%) $\uparrow$ & 95.465 & 95.338 \\\midrule
DiT-XL/2 & Held-out loss $\downarrow$ & 0.843682 & 0.844039 \\
    & Held-out MSE $\downarrow$ & 0.828761 & 0.829114 \\\bottomrule
\end{tabular}
\end{table}

\begin{samepage}
\section{Conclusion}\label{sec:conclusion}
\sys{} is the first system to enable efficient INT8 Transformer training on Armv9 CPUs. Across three Transformer models on LineShine, \sys{} accelerates single-die training by 4.36--5.19$\times$ over FP32 and 1.90--2.45$\times$ over BF16. At 1,024 ranks, it retains 75–80\% weak-scaling efficiency. Over 3,000 training steps, INT8 closely tracks the FP32 loss curves, and the final checkpoints achieve comparable quality on held-out data. Efficient INT8 training on many-core Arm CPUs requires system-level coordination. \sys{} achieves these gains at two levels. Its fused kernel accumulates SME integer outer products within each scale group and dequantizes the resulting partial sums in registers before combining them in the FP32 output. Across the training step, the quantized dataflow guides which tensors remain in HBM for reuse during backward, when they move between HBM and DDR, and when updated INT8 weights can be distributed. Together, the fused kernel and the runtime turn the INT8 throughput of many-core Arm CPUs into end-to-end training speedups.

\end{samepage}
\pagebreak
\balance
\bibliographystyle{IEEEtran}
\bibliography{references}
\end{document}